\pdfoutput=1
\documentclass[aps,prl,twocolumn,superscriptaddress,nofootinbib,floatfix]{revtex4-2}
\usepackage{amsmath,amssymb}
\usepackage{graphicx}
\usepackage[colorlinks=true,linkcolor=blue,citecolor=blue,urlcolor=blue]{hyperref}
\newcommand{\EllF}{\mathrm{F}}
\newcommand{\EllE}{\mathrm{E}}
\begin{document}

\title{The effective range of relativistic pairing}

\author{T.~G.~Khunjua}
\affiliation{The University of Georgia, GE-0171 Tbilisi, Georgia}

\date{December 18, 2026}

\begin{abstract}
\noindent For relativistic fermions with a contact attraction, a logarithm of the cutoff
survives trading the coupling for the scattering length as a third
parameter of the BCS--BEC crossover.  Its scale $\lambda$ fixes the effective
range of the pair, $r_e=-(4/\pi m)[\ln(2\lambda/m)-1]$, negative since the
$\gamma_5$ matrix element grows with energy.  In the nonrelativistic limit
at fixed $k_Fr_e$ the crossover is that of a Feshbach resonance whose closed
channel is the pair itself far above the mass.  Quark matter lies outside it;
in the Nambu--Jona-Lasinio model the pion decay constant fixes $\lambda$.
\end{abstract}

\maketitle

\textit{Introduction.}---Fermions with a weak attraction form a BCS
superfluid of large, overlapping Cooper pairs.  With a strong attraction they
bind into molecules, which form a Bose--Einstein condensate.  A single
mean-field ground state covers both regimes and the crossover between
them~\cite{Eagles1969,Leggett1980,NozieresSchmittRink1985}.  For
nonrelativistic fermions with a contact attraction, the crossover at zero
temperature depends on one parameter, the scattering length $a$ measured in
units of the spacing between the particles~\cite{Leggett1980}, and both the gap
equation and the density can be written in closed
form~\cite{MariniPistolesiStrinati1998,PapenbrockBertsch1999}.  A real
interaction has a second parameter at low energy, the effective range $r_e$,
which appears in the expansion of the $s$-wave phase shift,
\begin{equation}\label{eq:ere}
  k\cot\delta=-\frac{1}{a}+\tfrac12\,r_e\,k^{2}+\dots
\end{equation}
For a potential well of radius $R$, $r_e$ is of the order of $R$.  A large
negative effective range, much longer than the range of the force itself, is typical of a pair that
spends some of its time in a different state, a closed
channel, as near a narrow Feshbach resonance.  The crossover then depends also
on $k_Fr_e$~\cite{Petrov2004,GurarieRadzihovsky2007,ChinEtAl2010,Tajima2019}.

In dense quark matter the fermions are relativistic.  Quarks pair in colour
superconductors~\cite{BailinLove1984}, and at nonzero isospin chemical
potential quarks and antiquarks form a condensate of charged
pions~\cite{SonStephanov2001}.  The relativistic crossover has been studied
with contact
interactions~\cite{NishidaAbuki2005,Abuki2007,HeZhuang2007,SunHeZhuang2007,Brauner2008,He2010,HeMaoZhuang2013}
and in a boson--fermion model~\cite{DengSchmittWang2007}.  Unlike in the
nonrelativistic case, the coupling does not absorb the whole dependence on the
cutoff: when the coupling is expressed through the scattering length, a
logarithm of the cutoff is left over~\cite{Abuki2007,Brauner2008}, and the
cutoff becomes a third parameter of the crossover, besides the scattering
length and the density~\cite{HeZhuang2007}.

In this Letter we show that this parameter fixes an effective range.  With all momenta integrated, what remains of the cutoff is the scale $\lambda$ of
one logarithm.  For a pair of Dirac fermions of mass $m$ with the pairing vertex
$\gamma_5$, this scale fixes $r_e=-(4/\pi m)[\ln(2\lambda/m)-1]$.  The range is
negative because the matrix element of the vertex grows with energy; relativity alone does not make it negative.  The range is a property of two
particles in the vacuum.  In the nonrelativistic limit at fixed $k_Fr_e$, the crossover is that
of the two-channel model of a Feshbach resonance with the same scattering
length and effective range~\cite{GurarieRadzihovsky2007}.  We put in no second
channel; the pair itself, at relative momenta much larger than the mass, takes
its place.  To our knowledge, this reading of the cutoff has not been given
before.  Quark matter lies outside the nonrelativistic limit, and the
two-channel model does not describe it.  The closed-form equations and their
derivation are given in Ref.~\cite{prd}.  Here a circle drawn on the two levels
of a mode shows where the effective range and the closed channel come from.

\textit{The amplitude of two particles.}---Consider Dirac fermions of mass $m$
and chemical potential $\mu$ that pair with partners of opposite charge, with
a gap $\Delta$.  The pairing vertex between a fermion and an antifermion is
$\gamma_5$.  A mode of momentum $p$ has two levels,
\begin{equation}\label{eq:levels}
  E^{\pm}=\sqrt{(E_p\pm\mu)^{2}+\Delta^{2}},\qquad E_p=\sqrt{p^{2}+m^{2}},
\end{equation}
that of the antiparticle, $E^+$, and that of the particle, $E^-$.  At zero
temperature the mean-field potential is
\begin{equation}\label{eq:Omega}
  \Omega=\frac{\Delta^{2}}{G}-N\int_0^{\Lambda}\!dp\,p^{2}\bigl[E^{+}+E^{-}\bigr],
\end{equation}
where $G$ is the coupling, $N$ counts the species and includes the factor
$1/2\pi^{2}$ of the measure, and $\Lambda$ is an upper limit on the momentum.
As $\Lambda$ grows, the integral diverges as the fourth power, as the square
and as the logarithm of $\Lambda$~\cite{companion,prd}.  In the limit
$\Lambda\to\infty$, the first two divergences are absorbed by a constant and by
the coupling.
In the logarithm, $\ln\Lambda$ is replaced by $\ln\lambda$, and the scale
$\lambda$ is not fixed by the integral.  This limit is what we call ``with all
momenta integrated''.  The potential then has the closed form~\cite{prd}
\begin{equation}\label{eq:Ilam}
  \begin{gathered}
  \Omega=\frac{\Delta^{2}}{G}-N\,I_\lambda ,\\
  I_\lambda=\bigl(\mu^{2}\Delta^{2}-\tfrac14\rho^{4}\bigr)\ln\frac{2\lambda}{\ell_0}+\mathcal C(m,\mu,\Delta),
  \end{gathered}
\end{equation}
up to a constant.  Here $\rho^{2}=m^{2}+\Delta^{2}$, the energy $\ell_0$ equals
$m$ at $\Delta=0$ and $\mu<m$, and the finite part $\mathcal C$ contains
Legendre's three elliptic integrals (End Matter).

As $\Delta\to0$ at $\mu<m$, the gap equation
$\partial\Omega/\partial(\Delta^{2})=0$ becomes the condition for a pole of the
two-particle amplitude in the vacuum at total energy $2\mu$.  With
$q^{2}\equiv m^{2}-\mu^{2}$ it reads $1/(NG)=V_\lambda(q)$, where $V_\lambda$
is the loop $\int dp\,E_p\,p^{2}/(p^{2}+q^{2})$ with all momenta integrated,
\begin{equation}\label{eq:Vlam}
  \begin{split}
  V_\lambda(q)&=\frac{m^{2}}{4}+\Bigl(\frac{m^{2}}{2}-q^{2}\Bigr)\ln\frac{2\lambda}{m}\\
  &\quad-q\sqrt{m^{2}-q^{2}}\,\arccos\frac{q}{m} .
  \end{split}
\end{equation}
We define the scattering length at the two-particle
threshold~\cite{HeZhuang2007} by $(\pi m/2)/a=V_\lambda(0)-1/(NG)$.  Near the
threshold,
\begin{equation}\label{eq:Dexp}
  \begin{gathered}
  \frac{2}{\pi m}\Bigl[\frac{1}{NG}-V_\lambda(q)\Bigr]=-\frac{1}{a}+q-\tfrac12\,r_e\,q^{2}+O(q^{3}),\\
  r_e=-\frac{4}{\pi m}\Bigl[\ln\frac{2\lambda}{m}-1\Bigr] .
  \end{gathered}
\end{equation}
A bound pair corresponds to a zero at $q>0$.  Above the threshold, $q=-ik$, and
the left side, multiplied by the relativistic phase-space factor
$m/\sqrt{m^{2}+k^{2}}$, equals $k\cot\delta-ik$.  Hence
\begin{equation}\label{eq:kcot}
  k\cot\delta=-\frac{1}{a}+\frac12\Bigl[r_e+\frac{1}{a\,m^{2}}\Bigr]k^{2}+\dots,\qquad k\ll m .
\end{equation}
The second term in the bracket comes only from this factor and is small near
resonance, where $|1/a|\ll m^{2}|r_e|$.  The coefficient $r_e$ does not depend
on the coupling.  We call it the effective range of the
channel; at resonance, $1/a=0$, it equals the range in the phase shift.  At a given
mass it depends only on the scale: it is negative for $\lambda>\tfrac12e\,m$,
and its magnitude grows logarithmically with $\lambda$.
In $V_\lambda$ the logarithm of the scale multiplies only $\tfrac12m^{2}-q^{2}$,
so the scale enters the amplitude only through $a$ and $r_e$.  The higher-order
terms of
Eq.~\eqref{eq:Dexp} contain only the mass, and $m$, $a$ and $r_e$ determine the
amplitude at all energies.  If an upper limit $\Lambda$ is kept instead, the
range differs from that at $\lambda=\Lambda$ by terms of order $m/\Lambda^{2}$
(End Matter).  With all momenta integrated, $V_\lambda$ is the loop of
dimensional regularization~\cite{Farias2006} in the $\overline{\rm MS}$ scheme
with renormalization scale $2\lambda/e$~\cite{prd}, so the amplitude is Lorentz
invariant.

\begin{figure}[t]
  \includegraphics[width=\columnwidth]{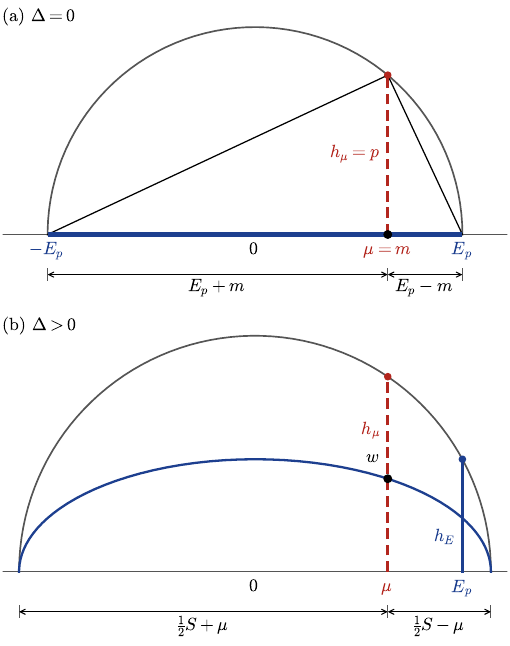}
  \caption{The circle of one mode.  (a)~The threshold of two particles in the
  vacuum, $\Delta=0$ and $\mu=m$.  The levels $E_p\pm m$ are the segments into
  which the point $\mu=m$ divides the diameter $2E_p$, and the height of the
  circle above this point is $p$, their geometric mean.  Cut at this point,
  the radius splits the weight of the mode, Eq.~\eqref{eq:weight}.  (b)~With a
  gap the levels are the distances from $w=(\mu,\Delta)$ to $\pm E_p$, the
  diameter $2E_p$ opens into the ellipse with foci $\pm E_p$ through $w$, and
  the circle has the diameter $S=E^{+}+E^{-}$.  The heights above $\mu$ and above $E_p$ are
  $h_\mu$ and $h_E$, the minor semi-axis of the ellipse.  Cut at $\mu$, the
  radius divides the charge of the mode, Eq.~\eqref{eq:chargesplit}.  Drawn
  for $p=1.2\,m$, $\mu=m$ and, in (b), $\Delta=0.7\,m$.}
  \label{fig:circle}
\end{figure}

\textit{The effective range from the circle.}---The levels~\eqref{eq:levels}
show where the logarithm comes from.  At $\Delta=0$ and $\mu<m$ they are
$E_p\pm\mu$, the two segments into which the point $\mu$ divides the diameter
$2E_p$ of a circle about the origin [Fig.~\ref{fig:circle}(a)].  Above $\mu$
the circle has the height $h_\mu$, the geometric mean of the two segments:
$h_\mu^{2}=E_p^{2}-\mu^{2}=p^{2}+q^{2}$.  The loop is therefore the sum over the
modes of the radius divided by the squared height,
$\int dp\,p^{2}E_p/h_\mu^{2}$.  Its derivative with respect to $\mu^{2}$ is
$Z\equiv\partial V_\lambda/\partial(\mu^{2})=\int dp\,p^{2}E_p/h_\mu^{4}$.  By
Eq.~\eqref{eq:Dexp}, $Z=\pi m/4q-\tfrac14\pi m\,r_e+O(q)$: the first term is the
threshold of two free particles, the second the effective range.  At the threshold, $\mu=m$, the
height is the momentum itself, $p^{2}=(E_p-m)(E_p+m)$, and the radius, cut at
$\mu=m$, splits the weight of a mode into two parts,
\begin{equation}\label{eq:weight}
  \frac{E_p}{p^{2}}=\frac{m}{p^{2}}+\frac{1}{E_p+m} .
\end{equation}
The first part is the weight of a nonrelativistic pair and gives the threshold
term.  The second is the inverse of the far segment of the diameter.  With an
upper limit $\Lambda$ the range is then (End Matter)
\begin{equation}\label{eq:bethe}
  r_e=\frac{4}{\pi}\int_\Lambda^{\infty}\frac{dp}{p^{2}}-\frac{4}{\pi m}\int_0^{\Lambda}\frac{dp}{E_p+m} .
\end{equation}
The first term comes from the modes missing above $\Lambda$.  It is the range
$4/(\pi\Lambda)$ of the nonrelativistic contact interaction and vanishes when
the limit is removed.  The second term contains the logarithm, because the far
segment grows only linearly with the momentum.  With all momenta integrated no
mode is missing, the logarithm is measured from $\lambda$, and
Eq.~\eqref{eq:bethe} gives the $r_e$ of Eq.~\eqref{eq:Dexp}.
Equation~\eqref{eq:bethe} is the momentum-space counterpart of Bethe's
formula~\cite{Bethe1949}.  Written as
$r_e=(4/\pi)\int_0^{\infty}(1-\chi_p^{2})\,dp/p^{2}$, where $\chi_p^{2}$ equals
$E_p/m$ below $\Lambda$ and vanishes above it, it has $1-\chi_p^{2}$ in place of
the difference between the squared free and true wave functions.  The modes
below $\Lambda$, where $\chi_p^{2}>1$, decrease the range.
Reference~\cite{WernerCastin2012} gives the formula in this form for fermions
on a lattice.

The sign comes from the pairing vertex.  The numerator $E_p$ of the loop is
$E_p^{2}/E_p$, and $E_p^{2}$ is, up to a factor of $8$, the squared matrix
element of $\gamma_5$ between a fermion with momentum $\mathbf p$ and an
antifermion with momentum $-\mathbf p$, summed over spins.  It grows with
energy, so the numerator exceeds its nonrelativistic value $m$ at every
momentum.  The Ward identity of the axial current relates the vertex
$\gamma^{0}\gamma_5$ to $\gamma_5$: for a fermion and an antifermion on the
mass shell with zero total momentum,
$\bar u\gamma^{0}\gamma_5v=(m/E_p)\,\bar u\gamma_5v$, and the squared matrix
element becomes $8m^{2}$.  With this vertex the numerator is $m^{2}/E_p$, below
$m$, and the effective range has no logarithm: it tends to $4/\pi m$ when any
momentum cutoff is removed, as for spinless relativistic particles with a
contact interaction at resonance~\cite{Pascalutsa2016}.

\textit{The closed channel.}---The circle also shows how, in the
nonrelativistic limit, the pair itself plays the part of the closed channel in
the medium.  With a gap, each level is the
distance from the point $w=(\mu,\Delta)$ to one of the points $\pm E_p$ on the
real axis.
The diameter $2E_p$ then opens into the ellipse with foci $\pm E_p$ through
$w$.  Its major axis is the sum $S=E^{+}+E^{-}$, and the circle of diameter
$S$ about the origin stands above $\mu$ at the height $h_\mu$,
$h_\mu^{2}=\tfrac14S^{2}-\mu^{2}$ [Fig.~\ref{fig:circle}(b)].  Cut at $\mu$,
its radius divides the charge of each mode, particles minus antiparticles,
into two parts,
\begin{equation}\label{eq:chargesplit}
  v_-^{2}-v_+^{2}=\frac{\mu\Delta^{2}}{E^{+}E^{-}}\Bigl[\frac{\mu}{h_\mu^{2}}+\frac{1}{S/2+\mu}\Bigr],
\end{equation}
for all $m$, $\mu$, $\Delta$ and $p$ (End Matter).  Here
$v_\mp^{2}=\tfrac12[1-(E_p\mp\mu)/E^{\mp}]$ are the occupations of the particle
and antiparticle states of the mode.  Far above the mass the second part
dominates: each mode carries the charge $\mu\Delta^{2}/p^{3}$, and the sum over
these modes grows logarithmically.

From Eq.~\eqref{eq:Ilam}, with two spin states and the Fermi momentum $k_F$
set, as usual, by the density, $n=k_F^{3}/3\pi^{2}$, the gap equation and the
density are~\cite{prd}
\begin{equation}\label{eq:Qinf}
  \begin{aligned}
  \bigl(\mu^{2}-m^{2}-\tfrac12\Delta^{2}\bigr)\ln\frac{2\lambda}{\ell_0}+D_0+\frac{\pi m}{2a}&=0,\\
  \mu\,\Delta^{2}\ln\frac{2\lambda}{\ell_0}+q_\mu&=\tfrac13k_F^{3},
  \end{aligned}
\end{equation}
where the finite parts $D_0$ and $q_\mu$, like $\mathcal C$, are expressed through
Legendre's three elliptic integrals (End Matter).  By Eq.~\eqref{eq:Dexp},
$\ln(2\lambda/m)=1-\tfrac14\pi m\,r_e$, so the equations depend on
$1/(k_Fa)$, $k_F/m$ and $k_Fr_e$.  For the two-channel
model~\cite{GurarieRadzihovsky2007}, in the same normalization, they read
\begin{equation}\label{eq:twochannel}
  \begin{gathered}
  \int_0^{\infty}\!\Bigl[\frac{k^{2}}{2E_k}-m\Bigr]dk+\frac{\pi m}{2}\Bigl[\frac{1}{a}-r_e\,m\,\mu_{\rm nr}\Bigr]=0,\\
  \tfrac13k_F^{3}=\int_0^{\infty}\!k^{2}v_k^{2}\,dk+\frac{\pi}{4}\,m^{2}|r_e|\,\Delta^{2},
  \end{gathered}
\end{equation}
with $\mu_{\rm nr}\equiv\mu-m$,
$E_k=\sqrt{(k^{2}/2m-\mu_{\rm nr})^{2}+\Delta^{2}}$ and
$v_k^{2}=\tfrac12[1-(k^{2}/2m-\mu_{\rm nr})/E_k]$.  The last term counts the
fermions bound in closed-channel molecules; for $r_e=0$ the equations reduce
to those of Ref.~\cite{MariniPistolesiStrinati1998}.  In the nonrelativistic
limit, $k_F/m\to0$ at fixed $1/(k_Fa)$ and $k_Fr_e$, one also has
$1/|a|\ll m$~\cite{HeZhuang2007}, and $\lambda$ is exponentially large.  In
this limit Eqs.~\eqref{eq:Qinf} become Eqs.~\eqref{eq:twochannel} term by
term~\cite{prd}.  Near the Fermi sphere the first part of
Eq.~\eqref{eq:chargesplit} is the occupation $v_k^{2}$ of the open channel.
Summed over the modes, the second part gives the closed-channel term; it
contains the same sum $\int dp/(E_p+m)$ as Eq.~\eqref{eq:bethe}.  Together with
a constant from $D_0$, the logarithm in the gap equation becomes the energy
dependence of the coupling, $-\tfrac12\pi m\,r_e\,m\mu_{\rm nr}$.  The far
segment of the diameter thus gives the effective range in the vacuum and, in
this limit, carries the closed channel in the medium.

\begin{figure}[t]
  \includegraphics[width=\columnwidth]{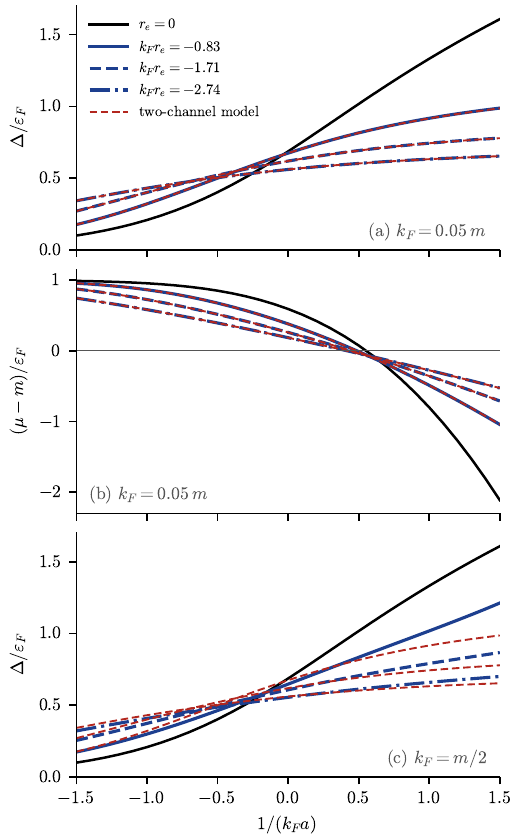}
  \caption{The crossover at three values of $k_Fr_e$ against $1/(k_Fa)$, in
  units of $\varepsilon_F=k_F^{2}/2m$: (a)~the gap and (b)~the chemical
  potential measured from the mass at $k_F=0.05\,m$, and (c)~the gap at
  $k_F=m/2$, where these values need $\lambda=5$, $20$ and $100\,m$.  Blue: the
  equations~\eqref{eq:Qinf}, with all momenta integrated.  Red dashes: the
  two-channel model~\eqref{eq:twochannel} with the same $a$ and $r_e$; in these
  units it does not depend on $k_F/m$, and its curves in (c) are those of (a).
  Black: $r_e=0$~\cite{MariniPistolesiStrinati1998}.  The data are those of
  Ref.~\cite{prd}.}
  \label{fig:crossover}
\end{figure}

Panels (a) and (b) of Fig.~\ref{fig:crossover} show this limit at
$k_F=0.05\,m$.  There the gap and the chemical potential from
Eqs.~\eqref{eq:Qinf} agree with those of the two-channel model with equal $a$
and $r_e$ to within $2\times10^{-3}\,\varepsilon_F$, and both lie far from the
crossover with $r_e=0$.  The negative effective range makes the gap and the
chemical potential depend less on the scattering length.  At weak attraction
the gap is larger and the chemical potential lower than for $r_e=0$; at strong
attraction the gap is smaller and the chemical potential higher.  In the sense
of
Ref.~\cite{GurarieRadzihovsky2007}, the resonance is narrow,
$\gamma_s=(8/\pi)/(k_F|r_e|)\ll1$, only if $\ln(2\lambda/m)\gg2m/k_F$.  If
$\lambda$ is held fixed instead, $k_Fr_e$ goes to zero as $k_F/m\to0$, and the
crossover approaches that of Ref.~\cite{MariniPistolesiStrinati1998}.

Outside the nonrelativistic limit, when $k_F$ is not small compared with the mass or the pair
is deeply bound, Eqs.~\eqref{eq:Qinf} are solved as they stand~\cite{prd}.  The
mass, the scattering length and the effective range still determine the
coupling and the scale, but the equations now depend on $k_F/m$ and are no
longer those of the two-channel model.
Figure~\ref{fig:crossover}(c) shows this at $k_F=m/2$, where the three values
of $k_Fr_e$ of panel (a) need only $\lambda=5$, $20$ and $100\,m$.  The gap
departs from the two-channel model, most strongly on the side of the bound
pair.  As
$\lambda$ grows, $|r_e|$ grows, and the gap depends more weakly on the
scattering length.  Any crossover computed with a fixed cutoff has a definite
effective range.  Reference~\cite{Brauner2008} used $k_F=0.2\,m$ and
$\Lambda=5\,m$, which corresponds to $k_Fr_e=-0.33$.
If $\lambda$ is chosen to give the same range, Eqs.~\eqref{eq:Qinf} reproduce
the zero-temperature gap of the equations of Ref.~\cite{Brauner2008}, solved
with its cutoff, to within $0.2$ per cent over the whole coupling range of its
Fig.~2~\cite{prd}.

\textit{Quark matter.}---In the Nambu--Jona-Lasinio (NJL) model the fermion is
a quark, and at a nonzero isospin chemical potential $\mu_I=2\mu$ the pair is
the charged pion~\cite{companion}.  The constituent quark mass $M$ is itself a condensate,
and the potential is
$\Omega=\tfrac12A'\rho^{2}-B'M-(N_c/\pi^{2})\,I_\lambda(M,\mu,\Delta)$ with
$\rho^{2}=M^{2}+\Delta^{2}$; the constant $A'$ contains the coupling, and $B'$
is proportional to the current quark mass~\cite{companion,prd}.
Three quantities of the vacuum, $M$, $f_\pi$ and $m_\pi$, fix $A'$, $B'$ and
$\lambda$, and of these only $M$ is not an observable~\cite{companion,prd}.  In
particular, the scale is not free: the pion decay constant fixes it through
$f_\pi^{2}=(N_cM^{2}/2\pi^{2})[\ln(2\lambda/M)-1]$~\cite{companion}.  The
quark--antiquark channel of the pion then has
\begin{equation}\label{eq:reNJL}
  r_e=-\frac{8\pi f_\pi^{2}}{N_cM^{3}}=-\frac{8\pi}{N_cM\,g_{\pi qq}^{2}}\approx-0.50\ \text{fm},
\end{equation}
for $M=303.5$~MeV and $f_\pi=92.4$~MeV~\cite{companion}.  In the second form,
$g_{\pi qq}=M/f_\pi$ is the pion--quark coupling in the chiral limit, given by
the Goldberger--Treiman relation, which expresses the axial Ward identity at
the pion pole~\cite{Nambu1960}.  This $r_e$ is the effective range that the
quark--antiquark channel would have at resonance, a property of two particles
in the vacuum.  The second form mirrors the two-channel relation
$r_e=-8\pi/(m^{2}g_s^{2})$, where $g_s$ is the coupling of the pair field to
two fermions~\cite{GurarieRadzihovsky2007}; $N_cg_{\pi qq}^{2}/M$ stands in
place of $g_s^{2}$.  The pion itself, however, is far from the nonrelativistic
limit.  It is deeply bound, with $q\approx M$ and $1/a\approx M$.  At this mass
$\ln(2\lambda/M)-1\approx0.6$, and $|r_e|=0.78/M$ is shorter than the quark
Compton wavelength.  The pion channel is thus far from a narrow resonance:
$r_e$ is not a measure of a closed-channel admixture in the pion, and the range
in its phase shift, $r_e+1/(aM^{2})$ in Eq.~\eqref{eq:kcot}, is positive.  The
scalar diquark of the two-flavour colour superconductor~\cite{Shovkovy2005},
two quarks paired by $C\gamma_5$, has the same loop as the pion channel: at
equal $M$ and $\lambda$ the two channels have the same $r_e$ and differ only in
their scattering lengths~\cite{prd}.

\textit{Conclusion.}---With all momenta integrated, the cutoff of the
relativistic BCS--BEC crossover is the scale $\lambda$ of one logarithm, and
this scale fixes the effective range of the pair channel.  The range is
negative, with a magnitude that grows logarithmically with the scale, because
the matrix element of $\gamma_5$ grows with energy.  On the circle of the two
levels, the logarithm is the sum over the modes of the inverse far segments,
which is Bethe's formula in momentum space.  In the medium the same segments
carry the closed channel: in the nonrelativistic limit at fixed $k_Fr_e$ the
crossover reduces to the two-channel model with equal $a$ and $r_e$.
Quark matter lies outside this limit.  In the NJL model the pion decay
constant fixes the scale once, in the vacuum, and the pion channel has
$r_e=-8\pi f_\pi^{2}/(N_cM^{3})$.  The same scale sets the position of the
Landau pole of the scattering amplitude~\cite{Rochev2009,prd}.  It would be
worth looking for such a negative effective range in lattice simulations of
four-fermion models, where its magnitude should grow logarithmically with the
inverse lattice spacing, and in Dirac materials, where the same two levels
occur~\cite{MizoguchiOgata2015,Hayasaka2026}.  We have worked in the
mean-field approximation and at zero temperature.

\textit{Data availability.}---The data shown in Fig.~\ref{fig:crossover} are
openly available, with the script that checks them, as ancillary files of
Ref.~\cite{prd}.

\begin{acknowledgments}
I am grateful to Prof.~Zhukovsky, Prof.~Klimenko, A.~Akhmeteli,
Academician~Kvinikhidze and Dr.~Zhokhov.

This work was supported by the Shota Rustaveli National Science Foundation of
Georgia (SRNSFG) under grant no.~FR-25-7544, ``Nonperturbative Analysis of the
QCD Critical Point: Regularization problems in the Effective Models and
Renormalization Group Techniques''.

During the preparation of the manuscript, Claude (Anthropic, Claude Fable 5.2)
helped to write and edit the text and the scripts that check the formulas and
draw the figures.  The author reviewed and revised all AI-assisted text and
takes full responsibility for the scientific content and final wording.
\end{acknowledgments}

\bibliography{refs}

\begin{thebibliography}{31}%
\makeatletter
\providecommand \@ifxundefined [1]{%
 \@ifx{#1\undefined}
}%
\providecommand \@ifnum [1]{%
 \ifnum #1\expandafter \@firstoftwo
 \else \expandafter \@secondoftwo
 \fi
}%
\providecommand \@ifx [1]{%
 \ifx #1\expandafter \@firstoftwo
 \else \expandafter \@secondoftwo
 \fi
}%
\providecommand \natexlab [1]{#1}%
\providecommand \enquote  [1]{``#1''}%
\providecommand \bibnamefont  [1]{#1}%
\providecommand \bibfnamefont [1]{#1}%
\providecommand \citenamefont [1]{#1}%
\providecommand \href@noop [0]{\@secondoftwo}%
\providecommand \href [0]{\begingroup \@sanitize@url \@href}%
\providecommand \@href[1]{\@@startlink{#1}\@@href}%
\providecommand \@@href[1]{\endgroup#1\@@endlink}%
\providecommand \@sanitize@url [0]{\catcode `\\12\catcode `\$12\catcode
  `\&12\catcode `\#12\catcode `\^12\catcode `\_12\catcode `\%12\relax}%
\providecommand \@@startlink[1]{}%
\providecommand \@@endlink[0]{}%
\providecommand \url  [0]{\begingroup\@sanitize@url \@url }%
\providecommand \@url [1]{\endgroup\@href {#1}{\urlprefix }}%
\providecommand \urlprefix  [0]{URL }%
\providecommand \Eprint [0]{\href }%
\providecommand \doibase [0]{https://doi.org/}%
\providecommand \selectlanguage [0]{\@gobble}%
\providecommand \bibinfo  [0]{\@secondoftwo}%
\providecommand \bibfield  [0]{\@secondoftwo}%
\providecommand \translation [1]{[#1]}%
\providecommand \BibitemOpen [0]{}%
\providecommand \bibitemStop [0]{}%
\providecommand \bibitemNoStop [0]{.\EOS\space}%
\providecommand \EOS [0]{\spacefactor3000\relax}%
\providecommand \BibitemShut  [1]{\csname bibitem#1\endcsname}%
\let\auto@bib@innerbib\@empty
\bibitem [{\citenamefont {Eagles}(1969)}]{Eagles1969}%
  \BibitemOpen
  \bibfield  {author} {\bibinfo {author} {\bibfnamefont {D.~M.}\ \bibnamefont
  {Eagles}},\ }\bibfield  {title} {\bibinfo {title} {{Possible pairing without
  superconductivity at low carrier concentrations in bulk and thin-film
  superconducting semiconductors}},\ }\href
  {https://doi.org/10.1103/PhysRev.186.456} {\bibfield  {journal} {\bibinfo
  {journal} {Phys. Rev.}\ }\textbf {\bibinfo {volume} {186}},\ \bibinfo {pages}
  {456} (\bibinfo {year} {1969})}\BibitemShut {NoStop}%
\bibitem [{\citenamefont {Leggett}(1980)}]{Leggett1980}%
  \BibitemOpen
  \bibfield  {author} {\bibinfo {author} {\bibfnamefont {A.~J.}\ \bibnamefont
  {Leggett}},\ }\bibfield  {title} {\bibinfo {title} {{Diatomic molecules and
  Cooper pairs}},\ }in\ \href {https://doi.org/10.1007/BFb0120125} {\emph
  {\bibinfo {booktitle} {Modern Trends in the Theory of Condensed Matter}}},\
  \bibinfo {series} {Lecture Notes in Physics}, Vol.\ \bibinfo {volume} {115},\
  \bibinfo {editor} {edited by\ \bibinfo {editor} {\bibfnamefont
  {A.}~\bibnamefont {Pekalski}}\ and\ \bibinfo {editor} {\bibfnamefont {J.~A.}\
  \bibnamefont {Przystawa}}}\ (\bibinfo  {publisher} {Springer},\ \bibinfo
  {address} {Berlin, Heidelberg},\ \bibinfo {year} {1980})\ p.~\bibinfo {pages}
  {13}\BibitemShut {NoStop}%
\bibitem [{\citenamefont {Nozi{\`e}res}\ and\ \citenamefont
  {Schmitt-Rink}(1985)}]{NozieresSchmittRink1985}%
  \BibitemOpen
  \bibfield  {author} {\bibinfo {author} {\bibfnamefont {P.}~\bibnamefont
  {Nozi{\`e}res}}\ and\ \bibinfo {author} {\bibfnamefont {S.}~\bibnamefont
  {Schmitt-Rink}},\ }\bibfield  {title} {\bibinfo {title} {{Bose condensation
  in an attractive fermion gas: from weak to strong coupling
  superconductivity}},\ }\href {https://doi.org/10.1007/BF00683774} {\bibfield
  {journal} {\bibinfo  {journal} {J. Low Temp. Phys.}\ }\textbf {\bibinfo
  {volume} {59}},\ \bibinfo {pages} {195} (\bibinfo {year} {1985})}\BibitemShut
  {NoStop}%
\bibitem [{\citenamefont {Marini}\ \emph {et~al.}(1998)\citenamefont {Marini},
  \citenamefont {Pistolesi},\ and\ \citenamefont
  {Strinati}}]{MariniPistolesiStrinati1998}%
  \BibitemOpen
  \bibfield  {author} {\bibinfo {author} {\bibfnamefont {M.}~\bibnamefont
  {Marini}}, \bibinfo {author} {\bibfnamefont {F.}~\bibnamefont {Pistolesi}},\
  and\ \bibinfo {author} {\bibfnamefont {G.~C.}\ \bibnamefont {Strinati}},\
  }\bibfield  {title} {\bibinfo {title} {{Evolution from BCS superconductivity
  to Bose condensation: analytic results for the crossover in three
  dimensions}},\ }\href {https://doi.org/10.1007/s100510050165} {\bibfield
  {journal} {\bibinfo  {journal} {Eur. Phys. J. B}\ }\textbf {\bibinfo {volume}
  {1}},\ \bibinfo {pages} {151} (\bibinfo {year} {1998})},\ \Eprint
  {https://arxiv.org/abs/cond-mat/9703160} {arXiv:cond-mat/9703160}
  \BibitemShut {NoStop}%
\bibitem [{\citenamefont {Papenbrock}\ and\ \citenamefont
  {Bertsch}(1999)}]{PapenbrockBertsch1999}%
  \BibitemOpen
  \bibfield  {author} {\bibinfo {author} {\bibfnamefont {T.}~\bibnamefont
  {Papenbrock}}\ and\ \bibinfo {author} {\bibfnamefont {G.~F.}\ \bibnamefont
  {Bertsch}},\ }\bibfield  {title} {\bibinfo {title} {{Pairing in low-density
  Fermi gases}},\ }\href {https://doi.org/10.1103/PhysRevC.59.2052} {\bibfield
  {journal} {\bibinfo  {journal} {Phys. Rev. C}\ }\textbf {\bibinfo {volume}
  {59}},\ \bibinfo {pages} {2052} (\bibinfo {year} {1999})},\ \Eprint
  {https://arxiv.org/abs/nucl-th/9811077} {arXiv:nucl-th/9811077} \BibitemShut
  {NoStop}%
\bibitem [{\citenamefont {Petrov}(2004)}]{Petrov2004}%
  \BibitemOpen
  \bibfield  {author} {\bibinfo {author} {\bibfnamefont {D.~S.}\ \bibnamefont
  {Petrov}},\ }\bibfield  {title} {\bibinfo {title} {{Three-boson problem near
  a narrow Feshbach resonance}},\ }\href
  {https://doi.org/10.1103/PhysRevLett.93.143201} {\bibfield  {journal}
  {\bibinfo  {journal} {Phys. Rev. Lett.}\ }\textbf {\bibinfo {volume} {93}},\
  \bibinfo {pages} {143201} (\bibinfo {year} {2004})},\ \Eprint
  {https://arxiv.org/abs/cond-mat/0404036} {arXiv:cond-mat/0404036}
  \BibitemShut {NoStop}%
\bibitem [{\citenamefont {Gurarie}\ and\ \citenamefont
  {Radzihovsky}(2007)}]{GurarieRadzihovsky2007}%
  \BibitemOpen
  \bibfield  {author} {\bibinfo {author} {\bibfnamefont {V.}~\bibnamefont
  {Gurarie}}\ and\ \bibinfo {author} {\bibfnamefont {L.}~\bibnamefont
  {Radzihovsky}},\ }\bibfield  {title} {\bibinfo {title} {{Resonantly paired
  fermionic superfluids}},\ }\href {https://doi.org/10.1016/j.aop.2006.10.009}
  {\bibfield  {journal} {\bibinfo  {journal} {Annals Phys.}\ }\textbf {\bibinfo
  {volume} {322}},\ \bibinfo {pages} {2} (\bibinfo {year} {2007})},\ \Eprint
  {https://arxiv.org/abs/cond-mat/0611022} {arXiv:cond-mat/0611022}
  \BibitemShut {NoStop}%
\bibitem [{\citenamefont {Chin}\ \emph {et~al.}(2010)\citenamefont {Chin},
  \citenamefont {Grimm}, \citenamefont {Julienne},\ and\ \citenamefont
  {Tiesinga}}]{ChinEtAl2010}%
  \BibitemOpen
  \bibfield  {author} {\bibinfo {author} {\bibfnamefont {C.}~\bibnamefont
  {Chin}}, \bibinfo {author} {\bibfnamefont {R.}~\bibnamefont {Grimm}},
  \bibinfo {author} {\bibfnamefont {P.}~\bibnamefont {Julienne}},\ and\
  \bibinfo {author} {\bibfnamefont {E.}~\bibnamefont {Tiesinga}},\ }\bibfield
  {title} {\bibinfo {title} {{Feshbach resonances in ultracold gases}},\ }\href
  {https://doi.org/10.1103/RevModPhys.82.1225} {\bibfield  {journal} {\bibinfo
  {journal} {Rev. Mod. Phys.}\ }\textbf {\bibinfo {volume} {82}},\ \bibinfo
  {pages} {1225} (\bibinfo {year} {2010})},\ \Eprint
  {https://arxiv.org/abs/0812.1496} {arXiv:0812.1496} \BibitemShut {NoStop}%
\bibitem [{\citenamefont {Tajima}(2019)}]{Tajima2019}%
  \BibitemOpen
  \bibfield  {author} {\bibinfo {author} {\bibfnamefont {H.}~\bibnamefont
  {Tajima}},\ }\bibfield  {title} {\bibinfo {title} {{Generalized crossover in
  interacting fermions within the low-energy expansion}},\ }\href
  {https://doi.org/10.7566/JPSJ.88.093001} {\bibfield  {journal} {\bibinfo
  {journal} {J. Phys. Soc. Jpn.}\ }\textbf {\bibinfo {volume} {88}},\ \bibinfo
  {pages} {093001} (\bibinfo {year} {2019})},\ \Eprint
  {https://arxiv.org/abs/1902.11081} {arXiv:1902.11081} \BibitemShut {NoStop}%
\bibitem [{\citenamefont {Bailin}\ and\ \citenamefont
  {Love}(1984)}]{BailinLove1984}%
  \BibitemOpen
  \bibfield  {author} {\bibinfo {author} {\bibfnamefont {D.}~\bibnamefont
  {Bailin}}\ and\ \bibinfo {author} {\bibfnamefont {A.}~\bibnamefont {Love}},\
  }\bibfield  {title} {\bibinfo {title} {{Superfluidity and superconductivity
  in relativistic fermion systems}},\ }\href
  {https://doi.org/10.1016/0370-1573(84)90145-5} {\bibfield  {journal}
  {\bibinfo  {journal} {Phys. Rep.}\ }\textbf {\bibinfo {volume} {107}},\
  \bibinfo {pages} {325} (\bibinfo {year} {1984})}\BibitemShut {NoStop}%
\bibitem [{\citenamefont {Son}\ and\ \citenamefont
  {Stephanov}(2001)}]{SonStephanov2001}%
  \BibitemOpen
  \bibfield  {author} {\bibinfo {author} {\bibfnamefont {D.~T.}\ \bibnamefont
  {Son}}\ and\ \bibinfo {author} {\bibfnamefont {M.~A.}\ \bibnamefont
  {Stephanov}},\ }\bibfield  {title} {\bibinfo {title} {{QCD at finite isospin
  density}},\ }\href {https://doi.org/10.1103/PhysRevLett.86.592} {\bibfield
  {journal} {\bibinfo  {journal} {Phys. Rev. Lett.}\ }\textbf {\bibinfo
  {volume} {86}},\ \bibinfo {pages} {592} (\bibinfo {year} {2001})},\ \Eprint
  {https://arxiv.org/abs/hep-ph/0005225} {arXiv:hep-ph/0005225} \BibitemShut
  {NoStop}%
\bibitem [{\citenamefont {Nishida}\ and\ \citenamefont
  {Abuki}(2005)}]{NishidaAbuki2005}%
  \BibitemOpen
  \bibfield  {author} {\bibinfo {author} {\bibfnamefont {Y.}~\bibnamefont
  {Nishida}}\ and\ \bibinfo {author} {\bibfnamefont {H.}~\bibnamefont
  {Abuki}},\ }\bibfield  {title} {\bibinfo {title} {{BCS-BEC crossover in a
  relativistic superfluid and its significance to quark matter}},\ }\href
  {https://doi.org/10.1103/PhysRevD.72.096004} {\bibfield  {journal} {\bibinfo
  {journal} {Phys. Rev. D}\ }\textbf {\bibinfo {volume} {72}},\ \bibinfo
  {pages} {096004} (\bibinfo {year} {2005})},\ \Eprint
  {https://arxiv.org/abs/hep-ph/0504083} {arXiv:hep-ph/0504083} \BibitemShut
  {NoStop}%
\bibitem [{\citenamefont {Abuki}(2007)}]{Abuki2007}%
  \BibitemOpen
  \bibfield  {author} {\bibinfo {author} {\bibfnamefont {H.}~\bibnamefont
  {Abuki}},\ }\bibfield  {title} {\bibinfo {title} {{BCS/BEC crossover in quark
  matter and evolution of its static and dynamic properties: from the atomic
  unitary gas to color superconductivity}},\ }\href
  {https://doi.org/10.1016/j.nuclphysa.2007.03.134} {\bibfield  {journal}
  {\bibinfo  {journal} {Nucl. Phys. A}\ }\textbf {\bibinfo {volume} {791}},\
  \bibinfo {pages} {117} (\bibinfo {year} {2007})},\ \Eprint
  {https://arxiv.org/abs/hep-ph/0605081} {arXiv:hep-ph/0605081} \BibitemShut
  {NoStop}%
\bibitem [{\citenamefont {He}\ and\ \citenamefont
  {Zhuang}(2007)}]{HeZhuang2007}%
  \BibitemOpen
  \bibfield  {author} {\bibinfo {author} {\bibfnamefont {L.}~\bibnamefont
  {He}}\ and\ \bibinfo {author} {\bibfnamefont {P.}~\bibnamefont {Zhuang}},\
  }\bibfield  {title} {\bibinfo {title} {{Relativistic BCS-BEC crossover at
  zero temperature}},\ }\href {https://doi.org/10.1103/PhysRevD.75.096003}
  {\bibfield  {journal} {\bibinfo  {journal} {Phys. Rev. D}\ }\textbf {\bibinfo
  {volume} {75}},\ \bibinfo {pages} {096003} (\bibinfo {year} {2007})},\
  \Eprint {https://arxiv.org/abs/hep-ph/0703042} {arXiv:hep-ph/0703042}
  \BibitemShut {NoStop}%
\bibitem [{\citenamefont {Sun}\ \emph {et~al.}(2007)\citenamefont {Sun},
  \citenamefont {He},\ and\ \citenamefont {Zhuang}}]{SunHeZhuang2007}%
  \BibitemOpen
  \bibfield  {author} {\bibinfo {author} {\bibfnamefont {G.}~\bibnamefont
  {Sun}}, \bibinfo {author} {\bibfnamefont {L.}~\bibnamefont {He}},\ and\
  \bibinfo {author} {\bibfnamefont {P.}~\bibnamefont {Zhuang}},\ }\bibfield
  {title} {\bibinfo {title} {{BEC-BCS crossover in the Nambu--Jona-Lasinio
  model of QCD}},\ }\href {https://doi.org/10.1103/PhysRevD.75.096004}
  {\bibfield  {journal} {\bibinfo  {journal} {Phys. Rev. D}\ }\textbf {\bibinfo
  {volume} {75}},\ \bibinfo {pages} {096004} (\bibinfo {year} {2007})},\
  \Eprint {https://arxiv.org/abs/hep-ph/0703159} {arXiv:hep-ph/0703159}
  \BibitemShut {NoStop}%
\bibitem [{\citenamefont {Brauner}(2008)}]{Brauner2008}%
  \BibitemOpen
  \bibfield  {author} {\bibinfo {author} {\bibfnamefont {T.}~\bibnamefont
  {Brauner}},\ }\bibfield  {title} {\bibinfo {title} {{BCS-BEC crossover in
  dense relativistic matter: collective excitations}},\ }\href
  {https://doi.org/10.1103/PhysRevD.77.096006} {\bibfield  {journal} {\bibinfo
  {journal} {Phys. Rev. D}\ }\textbf {\bibinfo {volume} {77}},\ \bibinfo
  {pages} {096006} (\bibinfo {year} {2008})},\ \Eprint
  {https://arxiv.org/abs/0803.2422} {arXiv:0803.2422} \BibitemShut {NoStop}%
\bibitem [{\citenamefont {He}(2010)}]{He2010}%
  \BibitemOpen
  \bibfield  {author} {\bibinfo {author} {\bibfnamefont {L.}~\bibnamefont
  {He}},\ }\bibfield  {title} {\bibinfo {title} {{Nambu-Jona-Lasinio model
  description of weakly interacting Bose condensate and BEC-BCS crossover in
  dense QCD-like theories}},\ }\href
  {https://doi.org/10.1103/PhysRevD.82.096003} {\bibfield  {journal} {\bibinfo
  {journal} {Phys. Rev. D}\ }\textbf {\bibinfo {volume} {82}},\ \bibinfo
  {pages} {096003} (\bibinfo {year} {2010})},\ \Eprint
  {https://arxiv.org/abs/1007.1920} {arXiv:1007.1920} \BibitemShut {NoStop}%
\bibitem [{\citenamefont {He}\ \emph {et~al.}(2013)\citenamefont {He},
  \citenamefont {Mao},\ and\ \citenamefont {Zhuang}}]{HeMaoZhuang2013}%
  \BibitemOpen
  \bibfield  {author} {\bibinfo {author} {\bibfnamefont {L.}~\bibnamefont
  {He}}, \bibinfo {author} {\bibfnamefont {S.}~\bibnamefont {Mao}},\ and\
  \bibinfo {author} {\bibfnamefont {P.}~\bibnamefont {Zhuang}},\ }\bibfield
  {title} {\bibinfo {title} {{BCS-BEC crossover in relativistic Fermi
  systems}},\ }\href {https://doi.org/10.1142/S0217751X13300548} {\bibfield
  {journal} {\bibinfo  {journal} {Int. J. Mod. Phys. A}\ }\textbf {\bibinfo
  {volume} {28}},\ \bibinfo {pages} {1330054} (\bibinfo {year} {2013})},\
  \Eprint {https://arxiv.org/abs/1311.6704} {arXiv:1311.6704} \BibitemShut
  {NoStop}%
\bibitem [{\citenamefont {Deng}\ \emph {et~al.}(2007)\citenamefont {Deng},
  \citenamefont {Schmitt},\ and\ \citenamefont {Wang}}]{DengSchmittWang2007}%
  \BibitemOpen
  \bibfield  {author} {\bibinfo {author} {\bibfnamefont {J.}~\bibnamefont
  {Deng}}, \bibinfo {author} {\bibfnamefont {A.}~\bibnamefont {Schmitt}},\ and\
  \bibinfo {author} {\bibfnamefont {Q.}~\bibnamefont {Wang}},\ }\bibfield
  {title} {\bibinfo {title} {{Relativistic BCS-BEC crossover in a boson-fermion
  model}},\ }\href {https://doi.org/10.1103/PhysRevD.76.034013} {\bibfield
  {journal} {\bibinfo  {journal} {Phys. Rev. D}\ }\textbf {\bibinfo {volume}
  {76}},\ \bibinfo {pages} {034013} (\bibinfo {year} {2007})},\ \Eprint
  {https://arxiv.org/abs/nucl-th/0611097} {arXiv:nucl-th/0611097} \BibitemShut
  {NoStop}%
\bibitem [{\citenamefont {Khunjua}(2026{\natexlab{a}})}]{prd}%
  \BibitemOpen
  \bibfield  {author} {\bibinfo {author} {\bibfnamefont {T.~G.}\ \bibnamefont
  {Khunjua}},\ }\href@noop {} {\bibinfo {title} {{The relativistic BCS--BEC
  crossover in closed form: the cutoff as an effective range}}} (\bibinfo
  {year} {2026}{\natexlab{a}}),\ \Eprint {https://arxiv.org/abs/2611.33018}
  {arXiv:2611.33018 [hep-ph]} \BibitemShut {NoStop}%
\bibitem [{\citenamefont {Khunjua}(2026{\natexlab{b}})}]{companion}%
  \BibitemOpen
  \bibfield  {author} {\bibinfo {author} {\bibfnamefont {T.~G.}\ \bibnamefont
  {Khunjua}},\ }\href@noop {} {\bibinfo {title} {{The Nambu--Jona-Lasinio model
  at isospin density in closed form: what a regularization can change}}}
  (\bibinfo {year} {2026}{\natexlab{b}}),\ \Eprint
  {https://arxiv.org/abs/2611.28323} {arXiv:2611.28323 [hep-ph]} \BibitemShut
  {NoStop}%
\bibitem [{\citenamefont {Farias}\ \emph {et~al.}(2006)\citenamefont {Farias},
  \citenamefont {Dallabona}, \citenamefont {Krein},\ and\ \citenamefont
  {Battistel}}]{Farias2006}%
  \BibitemOpen
  \bibfield  {author} {\bibinfo {author} {\bibfnamefont {R.~L.~S.}\
  \bibnamefont {Farias}}, \bibinfo {author} {\bibfnamefont {G.}~\bibnamefont
  {Dallabona}}, \bibinfo {author} {\bibfnamefont {G.}~\bibnamefont {Krein}},\
  and\ \bibinfo {author} {\bibfnamefont {O.~A.}\ \bibnamefont {Battistel}},\
  }\bibfield  {title} {\bibinfo {title} {{Cutoff-independent regularization of
  four-fermion interactions for color superconductivity}},\ }\href
  {https://doi.org/10.1103/PhysRevC.73.018201} {\bibfield  {journal} {\bibinfo
  {journal} {Phys. Rev. C}\ }\textbf {\bibinfo {volume} {73}},\ \bibinfo
  {pages} {018201} (\bibinfo {year} {2006})},\ \Eprint
  {https://arxiv.org/abs/hep-ph/0510145} {arXiv:hep-ph/0510145} \BibitemShut
  {NoStop}%
\bibitem [{\citenamefont {Bethe}(1949)}]{Bethe1949}%
  \BibitemOpen
  \bibfield  {author} {\bibinfo {author} {\bibfnamefont {H.~A.}\ \bibnamefont
  {Bethe}},\ }\bibfield  {title} {\bibinfo {title} {{Theory of the effective
  range in nuclear scattering}},\ }\href
  {https://doi.org/10.1103/PhysRev.76.38} {\bibfield  {journal} {\bibinfo
  {journal} {Phys. Rev.}\ }\textbf {\bibinfo {volume} {76}},\ \bibinfo {pages}
  {38} (\bibinfo {year} {1949})}\BibitemShut {NoStop}%
\bibitem [{\citenamefont {Werner}\ and\ \citenamefont
  {Castin}(2012)}]{WernerCastin2012}%
  \BibitemOpen
  \bibfield  {author} {\bibinfo {author} {\bibfnamefont {F.}~\bibnamefont
  {Werner}}\ and\ \bibinfo {author} {\bibfnamefont {Y.}~\bibnamefont
  {Castin}},\ }\bibfield  {title} {\bibinfo {title} {{General relations for
  quantum gases in two and three dimensions: Two-component fermions}},\ }\href
  {https://doi.org/10.1103/PhysRevA.86.013626} {\bibfield  {journal} {\bibinfo
  {journal} {Phys. Rev. A}\ }\textbf {\bibinfo {volume} {86}},\ \bibinfo
  {pages} {013626} (\bibinfo {year} {2012})},\ \Eprint
  {https://arxiv.org/abs/1204.3204} {arXiv:1204.3204} \BibitemShut {NoStop}%
\bibitem [{\citenamefont {Pascalutsa}(2016)}]{Pascalutsa2016}%
  \BibitemOpen
  \bibfield  {author} {\bibinfo {author} {\bibfnamefont {V.}~\bibnamefont
  {Pascalutsa}},\ }\bibfield  {title} {\bibinfo {title} {{Surpassing Wigner's
  causality bound in relativistic scattering with zero-range interaction}},\
  }in\ \href {https://doi.org/10.22323/1.253.0114} {\emph {\bibinfo {booktitle}
  {{8th International Workshop on Chiral Dynamics (CD2015)}}}},\ \bibinfo
  {series} {PoS}, Vol.\ \bibinfo {volume} {CD15}\ (\bibinfo {year} {2016})\ p.\
  \bibinfo {pages} {114},\ \Eprint {https://arxiv.org/abs/1402.4973}
  {arXiv:1402.4973} \BibitemShut {NoStop}%
\bibitem [{\citenamefont {Nambu}(1960)}]{Nambu1960}%
  \BibitemOpen
  \bibfield  {author} {\bibinfo {author} {\bibfnamefont {Y.}~\bibnamefont
  {Nambu}},\ }\bibfield  {title} {\bibinfo {title} {{Axial vector current
  conservation in weak interactions}},\ }\href
  {https://doi.org/10.1103/PhysRevLett.4.380} {\bibfield  {journal} {\bibinfo
  {journal} {Phys. Rev. Lett.}\ }\textbf {\bibinfo {volume} {4}},\ \bibinfo
  {pages} {380} (\bibinfo {year} {1960})}\BibitemShut {NoStop}%
\bibitem [{\citenamefont {Shovkovy}(2005)}]{Shovkovy2005}%
  \BibitemOpen
  \bibfield  {author} {\bibinfo {author} {\bibfnamefont {I.~A.}\ \bibnamefont
  {Shovkovy}},\ }\bibfield  {title} {\bibinfo {title} {{Two lectures on color
  superconductivity}},\ }\href {https://doi.org/10.1007/s10701-005-6440-x}
  {\bibfield  {journal} {\bibinfo  {journal} {Found. Phys.}\ }\textbf {\bibinfo
  {volume} {35}},\ \bibinfo {pages} {1309} (\bibinfo {year} {2005})},\ \Eprint
  {https://arxiv.org/abs/nucl-th/0410091} {arXiv:nucl-th/0410091} \BibitemShut
  {NoStop}%
\bibitem [{\citenamefont {Rochev}(2009)}]{Rochev2009}%
  \BibitemOpen
  \bibfield  {author} {\bibinfo {author} {\bibfnamefont {V.~E.}\ \bibnamefont
  {Rochev}},\ }\bibfield  {title} {\bibinfo {title} {{Properties of predictive
  formulation of the Nambu--Jona-Lasinio model and the ghost problem}},\ }\href
  {https://doi.org/10.1088/1751-8113/42/19/195403} {\bibfield  {journal}
  {\bibinfo  {journal} {J. Phys. A}\ }\textbf {\bibinfo {volume} {42}},\
  \bibinfo {pages} {195403} (\bibinfo {year} {2009})},\ \Eprint
  {https://arxiv.org/abs/0810.3364} {arXiv:0810.3364} \BibitemShut {NoStop}%
\bibitem [{\citenamefont {Mizoguchi}\ and\ \citenamefont
  {Ogata}(2015)}]{MizoguchiOgata2015}%
  \BibitemOpen
  \bibfield  {author} {\bibinfo {author} {\bibfnamefont {T.}~\bibnamefont
  {Mizoguchi}}\ and\ \bibinfo {author} {\bibfnamefont {M.}~\bibnamefont
  {Ogata}},\ }\bibfield  {title} {\bibinfo {title} {{Meissner effect of Dirac
  electrons in superconducting state due to inter-band effect}},\ }\href
  {https://doi.org/10.7566/JPSJ.84.084704} {\bibfield  {journal} {\bibinfo
  {journal} {J. Phys. Soc. Jpn.}\ }\textbf {\bibinfo {volume} {84}},\ \bibinfo
  {pages} {084704} (\bibinfo {year} {2015})},\ \Eprint
  {https://arxiv.org/abs/1502.05769} {arXiv:1502.05769} \BibitemShut {NoStop}%
\bibitem [{\citenamefont {Hayasaka}(2026)}]{Hayasaka2026}%
  \BibitemOpen
  \bibfield  {author} {\bibinfo {author} {\bibfnamefont {H.}~\bibnamefont
  {Hayasaka}},\ }\bibfield  {title} {\bibinfo {title} {{Gauge invariance,
  collective modes, and the justification of normal-state subtraction in Dirac
  superconductors}},\ }\href {https://doi.org/10.7566/JPSJ.95.124705}
  {\bibfield  {journal} {\bibinfo  {journal} {J. Phys. Soc. Jpn.}\ }\textbf
  {\bibinfo {volume} {95}},\ \bibinfo {pages} {124705} (\bibinfo {year}
  {2026})},\ \Eprint {https://arxiv.org/abs/2608.28485} {arXiv:2608.28485}
  \BibitemShut {NoStop}%
\bibitem [{DLM()}]{DLMF}%
  \BibitemOpen
  \href@noop {} {\bibinfo {title} {{NIST Digital Library of Mathematical
  Functions}}},\ \bibinfo {howpublished} {\url{https://dlmf.nist.gov/}, Chap.
  19}\BibitemShut {NoStop}%
\end{thebibliography}%

\appendix
\setcounter{equation}{0}
\renewcommand{\theequation}{A\arabic{equation}}
\section*{End Matter}

\textit{The loop at an upper limit.}---Stopped at $\Lambda$, the loop of
Eq.~\eqref{eq:Vlam} is
\begin{equation}\label{eq:Vclosed}
  \begin{gathered}
  V(\Lambda,q)=\frac{\Lambda E_\Lambda+m^{2}\operatorname{arsinh}(\Lambda/m)}{2}
  -q^{2}\,\operatorname{arsinh}\frac{\Lambda}{m}\\
  {}-q\sqrt{m^{2}-q^{2}}\,\Bigl[\frac{\pi}{2}-\arctan\frac{q\,E_\Lambda}{\Lambda\sqrt{m^{2}-q^{2}}}\Bigr] ,
  \end{gathered}
\end{equation}
with $E_\Lambda=\sqrt{\Lambda^{2}+m^{2}}$, analytic in $q$ through zero.  For
$q>0$ it is the integral, and for $q<0$, on the second sheet, it exceeds the
integral by $\pi|q|\sqrt{m^{2}-q^{2}}$; at $q=-ik$ it gives the phase of
Eq.~\eqref{eq:kcot}.  At a large $\Lambda$ it is
$\tfrac12\Lambda^{2}+V_\lambda(q)$ with $\lambda=\Lambda$, up to terms of the
order $\Lambda^{-2}$: the coupling takes the power, and the logarithm is left.

\textit{Bethe's formula.}---The expansion~\eqref{eq:Dexp}, which holds at an
upper limit as well, is
$V(q)=V(0)-\tfrac12\pi m\,q+\tfrac14\pi m\,r_eq^{2}+O(q^{3})$, so that
$Z=-\partial V/\partial(q^{2})=\pi m/4q-\tfrac14\pi m\,r_e+O(q)$.  At an upper
limit, by Eq.~\eqref{eq:weight},
\begin{equation}\label{eq:Zsplit}
  \begin{split}
  Z&=\int_0^{\Lambda}\!\frac{dp\,p^{2}\,E_p}{(p^{2}+q^{2})^{2}}\\
  &=\frac{\pi m}{4q}-\frac{m}{\Lambda}+\int_0^{\Lambda}\!\frac{dp}{E_p+m}+O(q),
  \end{split}
\end{equation}
since $\int_0^{\Lambda}dp\,p^{2}/(p^{2}+q^{2})^{2}=\pi/4q-1/\Lambda+O(q^{2})$
and $(E_p-m)/p^{2}=1/(E_p+m)$.  This is Eq.~\eqref{eq:bethe}, and with
$\int_0^{\Lambda}dp/(E_p+m)=\operatorname{arsinh}(\Lambda/m)-(E_\Lambda-m)/\Lambda$
it is the range $(4/\pi m)[E_\Lambda/\Lambda-\operatorname{arsinh}(\Lambda/m)]$
of Eq.~\eqref{eq:Vclosed}.

\textit{The charge of a mode.}---The levels~\eqref{eq:levels} are the distances
from the point $w=\mu+i\Delta$ to the points $\pm E_p$,
$E^{\pm}=|E_p\pm w|$, and their sum $S$ is the major axis of the ellipse with
foci $\pm E_p$ through $w$.  With $h_E$ its minor semi-axis,
\begin{equation}\label{eq:ellipse}
  \frac{S^{2}}{4}-h_E^{2}=E_p^{2},\qquad \frac{4\mu^{2}}{S^{2}}+\frac{\Delta^{2}}{h_E^{2}}=1 .
\end{equation}
The circle with the diameter $S$ about the origin stands above $\mu$ at the
height $h_\mu$, $h_\mu^{2}=\tfrac14S^{2}-\mu^{2}$, and the second of
Eqs.~\eqref{eq:ellipse} is the law of the two heights, $h_Eh_\mu=\tfrac12S\Delta$:
the ellipse is its circle compressed towards the major axis in the ratio
$h_E/\tfrac12S$, which takes the point of the circle above $\mu$ into $w$.
The charge of a mode is $v_-^{2}-v_+^{2}=\tfrac12\partial S/\partial\mu$, and
with $(E^{+})^{2}-(E^{-})^{2}=4\mu E_p$ and Eqs.~\eqref{eq:ellipse},
\begin{equation}\label{eq:charge}
  v_-^{2}-v_+^{2}=\frac{2\mu\,h_E^{2}}{E^{+}E^{-}S}=\frac{\mu\Delta^{2}}{E^{+}E^{-}}\,\frac{S/2}{h_\mu^{2}} .
\end{equation}
The radius cut at $\mu$, $\tfrac12S=\mu+(\tfrac12S-\mu)$, with
$h_\mu^{2}=(\tfrac12S-\mu)(\tfrac12S+\mu)$, gives
Eq.~\eqref{eq:chargesplit}.  At $\Delta=0$ and $\mu<m$ the ellipse is the
segment between its foci, $S=2E_p$ and $h_\mu^{2}=p^{2}+q^{2}$, and the same
weight $(S/2)/h_\mu^{2}$ is that of the loop [Fig.~\ref{fig:circle}(a)].

\textit{The finite parts.}---With the sides
$\ell_\pm=\sqrt{(m\pm\mu)^{2}+\Delta^{2}}$ of the triangle with base $[-m,m]$
and apex $w$, and $\rho^{2}=m^{2}+\Delta^{2}$, let
\begin{equation}\label{eq:data}
  \begin{aligned}
  h_m^{2}&=\tfrac14(\ell_++\ell_-)^{2}-m^{2}, &\qquad
  k^{2}&=\frac{h_m^{2}}{\ell_+\ell_-},\\
  h_{\mu0}^{2}&=\tfrac14(\ell_++\ell_-)^{2}-\mu^{2}, &
  \sin\varphi_1&=\frac{2\mu}{\ell_++\ell_-},\\
  \omega^{2}&=k^{2}\sin^{2}\varphi_1 , &
  g&=\frac{1}{2\mu\sqrt{\ell_+\ell_-}},\\
  \ell_0^{2}&=\ell_+\ell_-+\mu^{2} .
  \end{aligned}
\end{equation}
With Legendre's integrals $\EllF(\varphi,k)$, $\EllE(\varphi,k)$ and
$\Pi(\varphi;\alpha^{2},k)$ [Ref.~\cite{DLMF}, Sec.~19.2], let
$T_1=g\,\EllF(\varphi_1,k)$,
$T_2=g\,[\ell_+\ell_-\EllE(\varphi_1,k)-(h_{\mu0}^{2}-\Delta^{2})\EllF(\varphi_1,k)]$
and $J_1=g\,[\ell_+\ell_-\EllE(\varphi_1,k)-h_{\mu0}^{2}\Pi(\varphi_1;\omega^{2},k)]$.
The finite part of the potential~\eqref{eq:Ilam} is
\begin{equation}\label{eq:Cfin}
  \begin{aligned}
  \mathcal C&=\frac{\mu^{2}\Delta^{2}}{12}+\frac{\rho^{4}}{16}+\bigl(2\mu^{2}\Delta^{2}-\tfrac12\rho^{4}\bigr)J_1\\
  &\quad+\tfrac16\Delta^{2}\bigl[\mu^{2}\bigl(12\mu^{2}-11m^{2}+9\Delta^{2}\bigr)-3\rho^{4}\bigr]T_1\\
  &\quad+\bigl[\tfrac16\mu^{2}\bigl(2\mu^{2}-5m^{2}-25\Delta^{2}\bigr)+\tfrac12\rho^{4}\bigr]T_2 ,
  \end{aligned}
\end{equation}
and those of its derivatives, Eqs.~\eqref{eq:Qinf}, are
\begin{equation}\label{eq:finite}
  \begin{aligned}
  q_\mu&=2\mu\Bigl[-\frac{\Delta^{2}}{6}+\Delta^{2}\bigl(\mu^{2}-\tfrac13m^{2}+\Delta^{2}\bigr)T_1\\
  &\qquad{}+\tfrac13\bigl(\mu^{2}-m^{2}-5\Delta^{2}\bigr)T_2+\Delta^{2}J_1\Bigr],\\
  D_0&=\frac{\Delta^{2}}{4}-\frac{m^{2}}{2}\ln\frac{\ell_0}{m}
  +2\Bigl[\bigl(\mu^{2}(\mu^{2}-m^{2}-\tfrac12\Delta^{2})\\
  &\qquad{}+\Delta^{2}(\mu^{2}-\tfrac12\rho^{2})\bigr)T_1
  -\bigl(\tfrac52\mu^{2}-\tfrac12\rho^{2}\bigr)T_2\\
  &\qquad{}+\bigl(\mu^{2}-\tfrac12\rho^{2}\bigr)J_1\Bigr] .
  \end{aligned}
\end{equation}

\end{document}